\documentclass[sigconf]{acmart}
\AtBeginDocument{%
  }

\usepackage{multirow}
\usepackage{balance}

\copyrightyear{2027}
\acmYear{2027}
\setcopyright{cc}
\setcctype{by}
\acmConference[KDD '27]{Proceedings of the 33rd ACM SIGKDD Conference on Knowledge Discovery and Data Mining V.1}{August 01--05, 2027}{San Jose, CA, USA}
\acmBooktitle{Proceedings of the 33rd ACM SIGKDD Conference on Knowledge Discovery and Data Mining V.1 (KDD '27), August 01--05, 2027, San Jose, CA, USA}
\acmDOI{10.1145/3862868.3871507}
\acmISBN{979-8-4007-3134-1/2027/08}

\acmSubmissionID{106}

\begin{document}

\title{VLM-Guided Cross-Encoders for Scalable Search Relevance}

\author{Austin Jenkins}
\authornote{Both authors contributed equally to this research.}
\email{austinjenkins@pinterest.com}
\affiliation{%
  \institution{Pinterest, Inc.}
  \city{San Francisco}
  \state{CA}
  \country{USA}
}

\author{Han Wang}
\email{hanwang@pinterest.com}
\authornotemark[1]
\affiliation{%
  \institution{Pinterest, Inc.}
  \city{San Francisco}
  \state{CA}
  \country{USA}
}

\author{Sheng-Min Shih}
\email{sshih@pinterest.com}
\affiliation{%
  \institution{Pinterest, Inc.}
  \city{New York}
  \state{NY}
  \country{USA}
}

\author{Mukuntha Narayanan Sundararaman}
\email{mukuntha@pinterest.com}
\affiliation{%
  \institution{Pinterest, Inc.}
  \city{San Francisco}
  \state{CA}
  \country{USA}
}

\author{Bonnie Liu}
\email{bonnieliu@pinterest.com}
\affiliation{%
  \institution{Pinterest, Inc.}
  \city{San Francisco}
  \state{CA}
  \country{USA}
}

\author{Manas Pathak}
\email{mpathak@pinterest.com}
\affiliation{%
  \institution{Pinterest, Inc.}
  \city{San Francisco}
  \state{CA}
  \country{USA}
}

\author{Pak-Ming Cheung}
\email{pcheung@pinterest.com}
\affiliation{%
  \institution{Pinterest, Inc.}
  \city{Seattle}
  \state{WA}
  \country{USA}
}

\author{Xi Chen}
\email{xichen@pinterest.com}
\affiliation{%
  \institution{Pinterest, Inc.}
  \city{Seattle}
  \state{WA}
  \country{USA}
}

\author{Roberto Konow}
\email{rkonow@pinterest.com}
\affiliation{%
  \institution{Pinterest, Inc.}
  \city{San Francisco}
  \state{CA}
  \country{USA}
}

\renewcommand{\shortauthors}{Austin Jenkins et al.}

\begin{abstract}
High-quality search results are essential for fulfilling user intent. In Pinterest's search stack, semantic relevance scores are used during ranking and blending to maintain the overall quality of the search feed. This paper focuses on improving text-to-image relevance modeling to enhance search feed relevance. Prior production approaches use Large Language Models (LLMs) without visual grounding as relevance judges, then distill their predictions into lightweight bi-encoder student models to satisfy strict latency constraints. However, LLMs lack direct image understanding for text-to-image relevance scoring and fail to capture visual attributes that are essential for assessing query-Pin relevance. Bi-encoder models also have limited capacity to capture fine-grained interactions between queries and Pin content. To address these limitations, we propose a production-scale search relevance framework that fine-tunes a Vision-Language Model (VLM) as an offline multimodal judge and distills its graded predictions into a cross-encoder student that jointly encodes the query and Pin textual metadata with serving optimizations to meet production latency and scalability requirements. The proposed framework greatly improves relevance scoring quality, especially for complex multi-attribute queries. Extensive offline experiments and online A/B tests demonstrate major improvements in search feed relevance metrics. The framework has been successfully deployed on Pinterest search.

\end{abstract}

\ccsdesc[500]{Information systems~Retrieval models and ranking}
\ccsdesc[500]{Information systems~Web searching and information discovery}

\keywords{Search Relevance, Visual Search, Vision-Language Models, Cross-Encoders}



\maketitle

\section{Introduction}

Pinterest is a visual discovery platform that hosts billions of Pins and inspires over 600 million monthly active users worldwide \citep{pinterest2026q1}. 
Each Pin consists of an image or video and associated text, representing ideas that users can explore and save. Pinterest search is a key surface where users come with clear intent to find inspiring content that matches their information needs. Therefore, surfacing relevant visual content is essential to fulfilling their search intent. 

\begin{figure}
    \centering
    \includegraphics[width=\columnwidth]{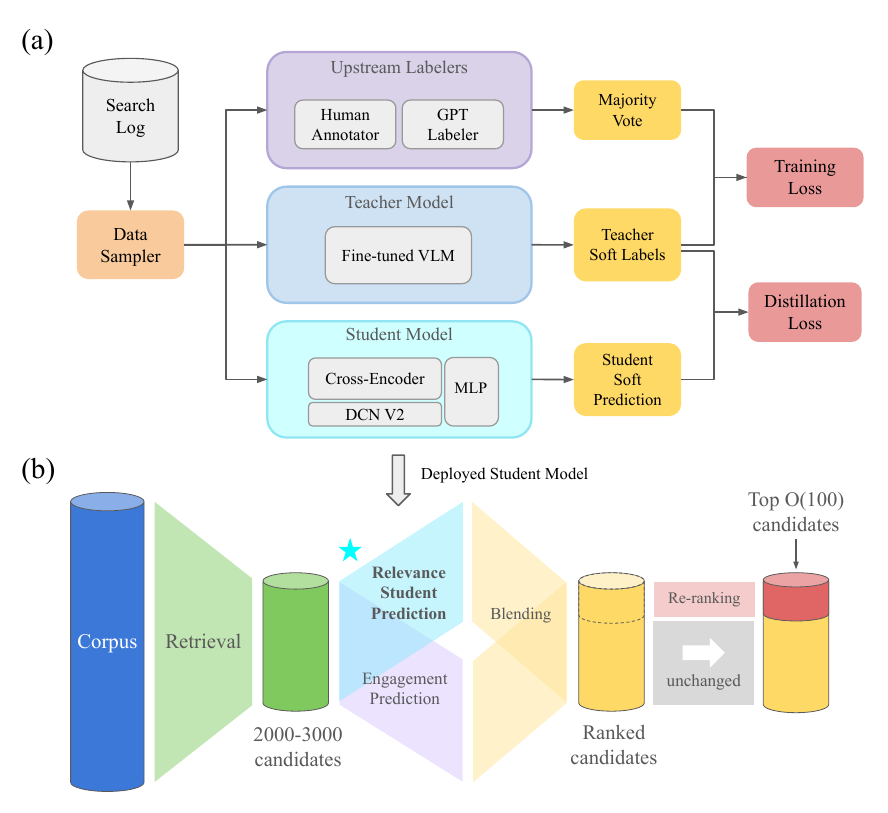}
    \caption{An overview of Pinterest's search relevance pipeline.  
    (a) Proposed distillation framework: 
    a VLM teacher is fine-tuned to produce graded relevance distributions, which serve as soft training labels for the cross-encoder student.
    (b) Online serving: At serving time, the retrieval stage first generates 2,000-3,000 candidate Pins, the cross-encoder student scores each query-Pin pair in the ranking stage, and downstream blending and reranking stages refine the top results using the predicted relevance scores.
    }
    \Description{Two-part overview of the Pinterest search relevance system. The first part shows offline knowledge distillation: a vision-language teacher consumes a query, Pin image, and Pin text, predicts a five-level relevance distribution, and supplies soft training labels to a student model that combines a query-Pin cross-encoder with a structured-feature tower. The second part shows online search serving: retrieval produces 2,000-3,000 candidate Pins, the relevance student scores the candidates, and subsequent ranking and blending stages produce the final search results.}
    \label{fig:system_overview}
\end{figure}

Pinterest search follows a modern multi-stage search recommendation pipeline consisting of retrieval, ranking, and blending, as shown in Figure \ref{fig:system_overview}. Semantic relevance scores are computed in the ranking stage alongside personalized engagement scores, then combined in blending to keep final results faithful to the user's query intent without over-personalizing to historical engagement. As a result, it is essential for the semantic relevance model to accurately capture the visual attributes of Pins that determine whether a result satisfies the query.

The prior production approach relies on LLM-to-student distillation, a well-established paradigm in industrial relevance modeling.
In this setup, an LLM teacher model scores query-Pin relevance using textual Pin metadata, and its judgments are distilled into a lightweight student model for online serving. However, this approach has two key limitations. First, the teacher model is often text-only and lacks direct image understanding~\citep{pinterest2024llmrelevance,ye2024bestpractices,shang2025walmartkd,xia2026reasoning}, approximating visual content through metadata or synthetic captions.
Second, the student is typically a bi-encoder
\citep{lu2020twinbert,yao2022reprbert,dey2025llmdistill4ads} that encodes the query and Pin independently, limiting fine-grained query-image interaction modeling.
These limitations are particularly harmful for complex queries involving multiple visual attributes, compositional intent, or negation, where relevance often depends on subtle visual evidence that textual metadata or independent embeddings fail to capture. As search queries become longer, more specific, and more conversational in the AI era, a more visual and interaction-aware relevance model is essential to maintain search quality.

To address these limitations, we propose a production-scale search relevance framework that fine-tunes an open-source VLM to directly capture the visual attributes of Pins alongside textual metadata, producing graded relevance judgments as offline supervision signals, and then distills them into a cross-encoder that jointly encodes the query and Pin text for fine-grained interaction modeling, with serving optimizations to meet production latency requirements. 
Figure~\ref{fig:system_overview}(a) illustrates this proposed distillation framework, and Figure~\ref{fig:system_overview}(b) shows how the resulting relevance student is deployed in Pinterest's search stack.
The proposed framework yields substantial gains in search feed relevance, particularly for complex multi-attribute queries, and has been successfully integrated into Pinterest search.

Our contributions are as follows: 
\begin{itemize}
    \item We propose a VLM-guided cross-encoder framework for text-to-image search relevance modeling, where a fine-tuned VLM teacher supervises a cross-encoder student that jointly encodes query-Pin pairs for fine-grained interaction modeling at production scale.
    \item We present multiple serving optimizations that enable the cross-encoder student to meet production latency requirements while achieving strong relevance scoring accuracy. 
    \item We deploy the framework on Pinterest search and demonstrate significant improvements in search feed relevance through extensive offline evaluation and online A/B testing, particularly for complex multi-attribute queries.
\end{itemize}

\section{Related Work}
\label{sec:related}

Our work draws on three lines of research: LLM/VLM-as-a-judge, knowledge distillation for search relevance, and cross-encoder relevance scoring. We review the most relevant work in each area and identify the gaps that motivate our approach for a production-scale, multimodal relevance system.

\subsection{LLM- and VLM-as-a-Judge for Relevance}
\label{sec:rel:judge} 
\citet{thomas2024large} showed at web scale that a calibrated LLM can predict searcher
preferences with accuracy comparable to human labelers, and \citet{upadhyay2024umbrela} reproduced this with GPT-4o on TREC Deep Learning tracks;
\citet{faggioli2023perspectives} and \citet{rahmani2024llmjudge} further formalize the practice and
benchmark its reliability. 
The multimodal analogue is less mature: \citet{chen2024mllmjudge} find vision-language judges align with human preferences on pairwise comparison but diverge on absolute scoring.
For image relevance, prior work evaluates zero-shot \citep{yang2024vlmjudgment,terragni2024evaluating} and few-shot \citep{pires2025expanding} prompting, while \citet{wang2026advancing} extend VLM-based relevance assessment to web-scale search. These approaches primarily serve as offline evaluation instruments rather than supervision for deployed models.  
Our direct predecessor~\citep{pinterest2024llmrelevance} distills a text-only relevance teacher into a servable student, but the teacher is caption-mediated: the image reaches it as VLM-generated text rather than pixels. 
To address this gap, in this work we fine-tune a VLM as a graded relevance judge and use it as a training-label oracle to supervise a production model, a setting not addressed by prior work.

\subsection{Knowledge Distillation for Search Relevance}
\label{sec:rel:distill}
Distilling a large teacher's relevance signal into a small, low-latency student for ranking is established industrial practice~\citep{hofstatter2020improving,choi2021improving,dey2025llmdistill4ads,ye2024bestpractices,shang2025walmartkd,zhao2025explainable}, with differences primarily in model architecture and training objectives. In most cases, however, the teacher is a text-only LLM that never observes the candidate image.
Prior work on efficient vision-language models has primarily focused on distilling or compressing CLIP-style dual-encoder representations \citep{wu2023tinyclip, vasu2023mobileclip}. More recent efforts have extended multimodal instruction tuning and compact multimodal LLM design to larger vision-language assistants \citep{liu2023visual, zhu2023minigpt4, chu2023mobilevlm}. 
Distilling a pixel-grounded multimodal teacher into a production cross-encoder student for relevance ranking remains largely unexplored.

\subsection{Cross-Encoders as Ranking Modules}
\label{sec:rel:crossenc}

Cross-encoders are powerful but expensive: industrial systems typically confine them to a small top-$k$ reranking stage~\citep{nogueira2019monobert} or replace them with cheaper bi-encoders \citep{baltescu2022itemsage,agarwal2024omnisearchsage,liu2021que2search} and late-interaction approximations~\citep{humeau2019poly}. 
Industrial systems accordingly fold the transformer relevance signal into ranking as a separate
component or a distilled surrogate, typically via cross-encoder-to-bi-encoder distillation or precomputed two-tower representations~\citep{lu2020twinbert,guo2020detext,yao2022reprbert,jiang2020bert2dnn,dahlmann2021ebert}.
\citet{nogueira2019multistage} propose the idea of multi-stage ranking using transformer models but do not evaluate it at web scale. 
\citet{crossjem2024} retain true cross-attention in the ranking path;
however, their system is text-only, targets sponsored-keyword short-text ranking, and covers fewer candidates than our setting.
\citet{shang2025walmartkd} is the closest 
prior work that deploys cross-encoder models for ranking, but it does not use a multimodal VLM teacher, and the precompute-and-cache serving strategy does not address the challenge of serving cross-attention at Pinterest-scale candidate corpus size. Other prior work provides limited coverage of the serving optimizations needed to deploy cross-encoders under production latency constraints.

To the best of our knowledge, no prior work combines all of the following:  
a VLM as a multimodal relevance teacher that produces graded judgments used as a training-label oracle; distillation into a cross-encoder scoring module embedded inside a feature-rich production ranker; and serving full query-candidate cross-attention under production latency constraints. 

\section{Methodology}

In this section, we present our VLM-guided cross-encoder pipeline for improving search relevance. We begin by formalizing the relevance prediction task
in Section \ref{sec:prob_statement}. We then elaborate on how we fine-tune a VLM as a multimodal teacher model (Section \ref{sec:vlm_teacher}) and distill it into a cross-encoder
student for online serving (Section \ref{sec:cross_encoder_student}). Finally, we cover the serving optimizations that enable online deployment within our latency budget (Section \ref{sec:online_serving}).

\subsection{Problem Statement}
\label{sec:prob_statement}

At Pinterest, semantic relevance between search queries and Pins is assessed using a five-level rating scale: Highly Relevant (L5), Relevant (L4), Marginally Relevant (L3), Irrelevant (L2), and Highly Irrelevant (L1). 
Given a query $q$ and a candidate Pin $p$, the search relevance model predicts a probability distribution $P(y \mid q, p)$ over the five relevance levels. 
In the production search stack (Figure~\ref{fig:system_overview}(b)), the relevance model scores are used in the ranking and blending stages: after retrieval, the relevance model scores each query-Pin pair, and blending combines relevance with engagement signals to keep results faithful to query intent. Our work improves this relevance signal, leaving the downstream reranking unchanged.

\subsection{Fine-tuned VLMs for Relevance Scoring}
\label{sec:vlm_teacher}

Accurately assessing query-Pin relevance requires reasoning over both the visual content that users see and the textual metadata associated with the Pin. Text-only LLMs lack direct visual understanding and may miss query-relevant attributes that are only present in the image. To overcome this challenge, we fine-tune an open-source VLM to score the relevance between a search query and a Pin on a 5-level scale, jointly consuming the Pin image and its associated textual metadata. Unlike prior LLM-based teachers, the fine-tuned teacher reads the Pin image directly rather than relying on synthetic captions, eliminating a lossy captioning step and grounding its judgment in the visual content shown to users. The multimodal teacher is then deployed offline as a batch labeler, generating graded relevance labels for millions of samples per day at scale.

\subsubsection{Model Architecture and Training} 
\begin{figure}[h]
  \centering
  \includegraphics[width=0.8\linewidth]{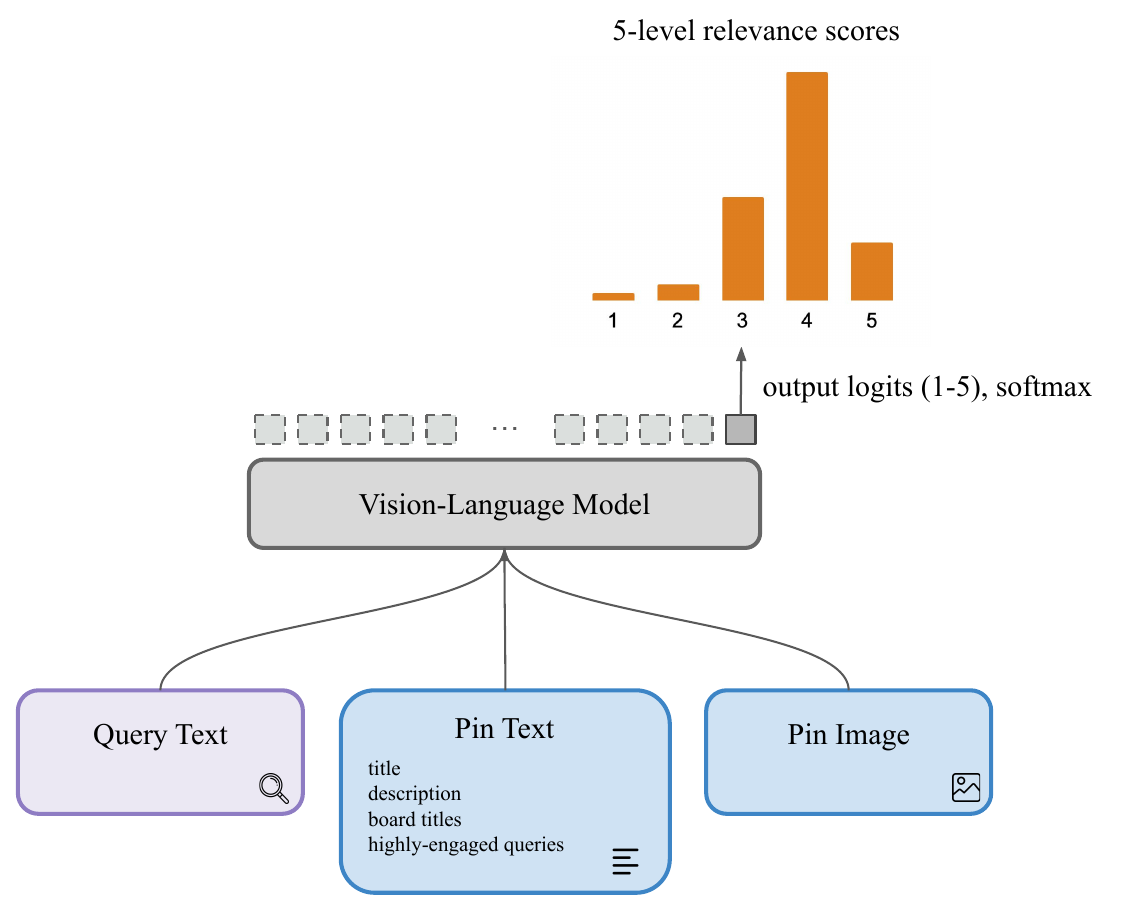}
  \caption{The fine-tuned VLM takes query text, Pin image, and textual metadata as input and outputs a 5-level relevance score distribution.}
  \Description{Overview of the VLM-based relevance labeling pipeline. The model takes three types of inputs: query text, Pin text (comprising title, description, board titles, and historically highly engaged queries), and Pin image. The Vision-Language Model produces output logits over five relevance levels ('1'-'5'), which are converted to a probability distribution via softmax to yield a 5-level relevance score.}
  \label{fig:model_architecture}
\end{figure}

We use the open-source Qwen3-VL-4B-Instruct \cite{bai2025qwen3} as the VLM backbone. 
As illustrated in Figure~\ref{fig:model_architecture}, each example $x=(q,p)$ is rendered into a chat prompt that combines the Pin image with structured text fields, including the query, the Pin title and description, titles of user-curated boards the Pin has been saved to, and historically high-engagement search queries for the Pin. 
At inference time, we take the next-token logits $\mathbf{z}\in
\mathbb{R}^{|V|}$, where $V$ is the model vocabulary, restrict them to the token ids $(t_1,\dots,t_5)$ of the five rating
labels ``1''-``5'', and apply a softmax to obtain the categorical distribution over relevance grades: 
\begin{equation}
\label{eq:vlm-head}
    P(y=l \mid x) = \frac{\exp(z_{t_l})}{\sum_{l'=1}^{5}\exp(z_{t_{l'}})},
    \quad l\in\{1,\dots,5\}.
\end{equation} 
The relevance labels serve as the training target, while this predicted distribution serves as the soft label distilled to the student model. 
We fine-tune the language-model component with LoRA \citep{hu2022lora} while freezing the vision tower and aligner, minimizing the pointwise cross-entropy loss. 

\subsubsection{VLM Inference Efficiency} 

The teacher performs offline batch inference over millions of query-Pin pairs, so throughput is critical. We deploy it as a Ray \citep{moritz2018ray} batch-inference job using the vLLM \citep{kwon2023efficient} inference engine, which supports distributed scale-out across GPU workers. The throughput gain comes mainly from two optimizations. First, single-token constrained decoding: since the score is read from the first output position, we cap generation at one token and constrain sampling to the five label tokens; vLLM further exploits paged-attention KV caching and continuous batching. Second, image prefetching: images are downloaded and decoded on a pool of CPU workers ahead of the GPU stage, overlapping network-bound image acquisition with GPU-bound generation to prevent GPUs from stalling on image I/O.

\subsection{Distillation to Cross-Encoder Model}
\label{sec:cross_encoder_student}

\subsubsection{Bi-Encoder vs. Cross-Encoder}

Directly deploying the VLM teacher would be prohibitively expensive for latency-sensitive ranking and blending. To transfer the teacher's multimodal relevance capability into a production-compatible model, we distill it into the existing student relevance stack. Prior student variants use bi-encoder architectures that encode query text and Pin text independently, allowing them to interact only through downstream feature fusion. This design is efficient, but it limits explicit modeling of token-level correspondences such as attribute binding, intent disambiguation, or localized matches between a short query and a specific phrase in the Pin metadata. Such interactions are essential for fully absorbing the teacher's fine-grained judgments. We therefore augment the student with a multilingual cross-encoder module that jointly encodes the query and Pin text in a single transformer, allowing every query token to attend to every Pin token. This token-level interaction is especially useful for short, underspecified, and compositionally complex search queries, where small textual details often determine whether a result is relevant. This module provides the interaction capacity needed to inherit the teacher's semantic judgments while preserving compatibility with the production ranking stack.

\subsubsection{Cross-Encoder Architecture}

\begin{figure}[h!]
  \centering
  \includegraphics[width=1.0\linewidth]{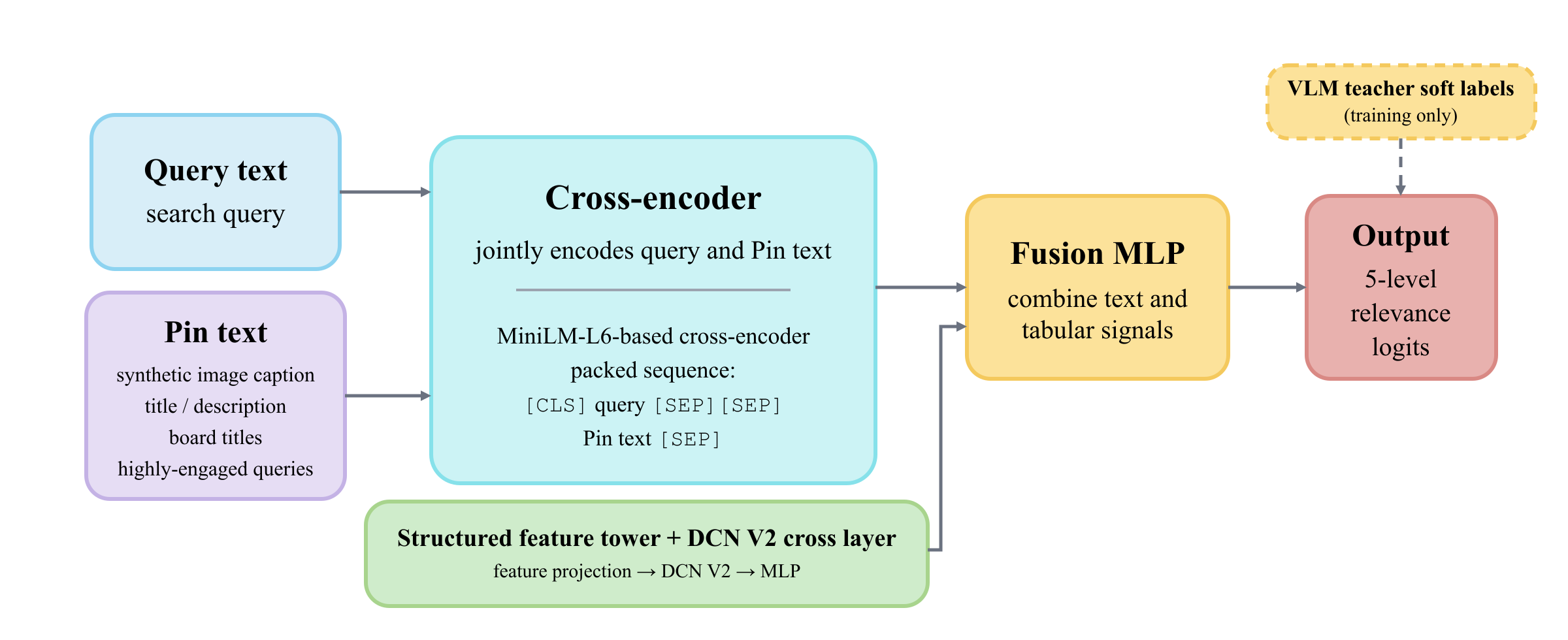}
  \caption{Simplified architecture of the cross-encoder student relevance model. Query text and Pin text are jointly encoded by a multilingual cross-encoder, fused with the existing structured feature stack, and mapped to 5-level relevance logits. During training, the VLM teacher provides soft labels for distillation.}
  \Description{A simplified cross-encoder student architecture. Query text and Pin text feed into a cross-encoder block, which is combined with an existing structured feature stack in a fusion MLP. The output is a 5-level relevance logit vector, and VLM teacher soft labels supervise training.}
  \label{fig:cross_encoder_student_architecture}
\end{figure}

We instantiate the student text module with multilingual MiniLM~\citep{wang2020minilm} because it offers a favorable accuracy-latency trade-off for cross-lingual ranking. Figure~\ref{fig:cross_encoder_student_architecture} summarizes the resulting architecture. For each query-Pin pair, the cross-encoder consumes a packed sequence
\begin{equation}
\label{eq:packed_input}
s = \texttt{[CLS]}\; q \;\texttt{[SEP]}\,\texttt{[SEP]}\; t_p \;\texttt{[SEP]},
\end{equation}
where $q$ is the query text and $t_p$ is the Pin text. 
The doubled \texttt{[SEP]} follows the segment-pair convention of the underlying tokenizer, which separates the two text segments with two consecutive separator tokens; we keep it so the input distribution matches the encoder's pretraining. 
The Pin text is obtained by concatenating the synthetic image caption with the complementary metadata shared with the VLM teacher, specifically, 
\begin{equation}
\label{eq:pin_text}
\begin{aligned}
t_p ={}& \mathrm{caption} \oplus \mathrm{title} \oplus \mathrm{description} \\
       &{} \oplus \mathrm{board\_titles} \oplus \mathrm{engaged\_queries},
\end{aligned}
\end{equation}
and $\oplus$ denotes token-sequence concatenation. 
The synthetic caption provides a text proxy for visual content, enabling the cross-encoder to better inherit the teacher's visually grounded judgments.

The cross-encoder complements the student's existing structured feature stack with representations that capture direct query-Pin interactions unavailable to tabular or independently encoded text features. The structured module retains the lexical, behavioral, and contextual signals that already perform well in production.
Concretely, normalized sparse, dense, categorical, and embedding features are concatenated, projected to a lower-dimensional space, passed through a full-rank DCNv2 \citep{Wang2020DCNVI} cross layer, and then reduced by an MLP before fusion with the cross-encoder representation. A shared prediction head 
finally 
outputs 5-level relevance logits over the same labels as the teacher. 
This hybrid design lets the student absorb the teacher's fine-grained semantic judgments while remaining compatible with the broader ranking stack. In particular, PinCLIP visual representations~\citep{Beal2026PinCLIPLF}, used as a feature in the model, complement the cross-encoder by contributing image-level visual understanding that the text-only cross-encoder cannot capture.

\subsubsection{Distillation Setup}

Training follows the teacher-student distillation pipeline shown in Figure~\ref{fig:system_overview}(a). 
The fine-tuned VLM teacher assigns each query-Pin pair a soft relevance distribution over the five relevance levels, and these teacher-derived targets supervise the student at scale through the distillation loss. Using soft labels is important in this setting because they preserve the teacher's uncertainty structure and inter-grade similarity, rather than collapsing relevance into a single hard class. The student is therefore optimized with cross-entropy against the 5-level teacher distribution, enabling it to inherit the teacher's graded semantic judgments while remaining fully compatible with existing ranking interfaces and serving constraints.

\subsection{Online Serving}
\label{sec:online_serving}

\subsubsection{Challenges}

Embedding a cross-encoder inside an online ranking system introduces two immediate bottlenecks: repeated tokenization and transformer latency. A naive implementation would tokenize the same query separately for every candidate Pin and run a long, deep transformer on the critical serving path, which is prohibitively expensive for a production system serving on the order of ten thousand queries per second at peak. The deployment problem is therefore not only to improve relevance, but to do so within a serving stack that already depends on TorchScript packaging, high-throughput GPU batching, and CUDA-graph-friendly execution. Any viable cross-encoder must fit this interface rather than require a bespoke serving system.

\subsubsection{Pre-Tokenization and CUDA-Graph Serving}

\begin{figure}[h]
  \centering
  \includegraphics[width=1.0\linewidth]{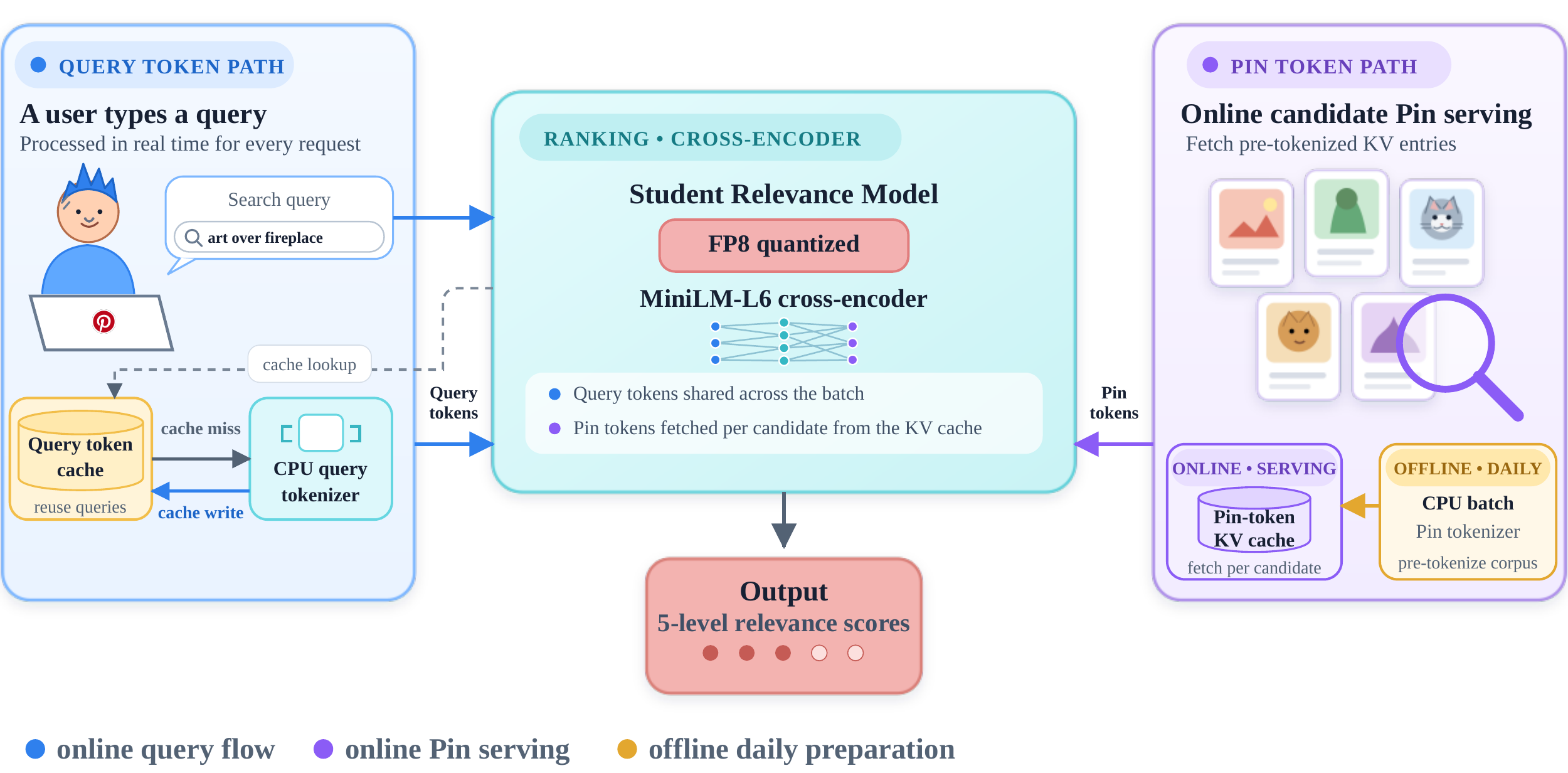}
  \caption{Serving architecture for the deployed cross-encoder student. Query text is tokenized online on CPU and reused across candidates, while Pin text is tokenized offline on CPU and stored in a
  KV cache.
  The FP8-quantized student model consumes both token streams to produce 5-level relevance scores. }
  \Description{Serving architecture for the cross-encoder student. An online query path checks a query token cache and falls back to a CPU query tokenizer on cache miss. An offline daily CPU batch tokenizes Pin text and uploads it to a Pin token
  KV cache. The FP8-quantized student relevance model reads query tokens and Pin tokens from these paths and outputs 5-level relevance scores.}
  \label{fig:cross_encoder_serving_architecture}
\end{figure}

To eliminate redundant tokenization work, we split tokenization across offline and online stages, as illustrated in Figure~\ref{fig:cross_encoder_serving_architecture}. Pin-side text is tokenized in a daily CPU batch pipeline and stored in a KV store with the remaining Pin features. Queries first pass through an existing query-understanding path that normalizes and rewrites the query, extracts entities, and produces query-level features. The resulting query text is tokenized once on CPU; its token IDs are passed to ranking alongside these query features, reused across all candidates, and cached for repeated queries. At scoring time, the ranker assembles the packed sequence and attention mask, behaving identically to a standard cross-encoder despite sourcing query tokens online and Pin tokens offline.

This split-tokenization design is critical for two reasons. First, it removes the dominant source of avoidable CPU overhead in the naive implementation. Second, it preserves compatibility with our existing CUDA-graph-based inference path: the sequence combiner is implemented entirely with tensor operations, avoiding host synchronization and allowing graph capture to remain stable. We reserve a fixed 16-token budget for the query side. Based on sampled production traffic, only 0.13\% of queries exceed this budget and require truncation, allowing most sequence capacity to be allocated to Pin text.

\subsubsection{Quantization}

Reducing latency further requires improving the efficiency of the transformer and MLP layers on the serving path. We therefore evaluate FP8 quantization \citep{Kuzmin2022FP8QT} for the relevance student as a systems-focused serving optimization, while preserving compatibility with our existing deployment stack and inference interfaces. This treatment covers the bulk of the linear layers in the cross-encoder and text head, while the final prediction layer remains in BF16 because that output shape does not benefit from the same FP8 Tensor Core path. For a representative 6-layer, 50-token student, FP8 quantization reduces model-only batch latency by up to 11.94\% across supported production batch sizes, with an approximately 10\% reduction observed overall in production.

\subsubsection{Model Depth and Sequence Length Tuning}

Reducing runtime further requires shortening both the sequence and the network depth. However, sequence reduction is not a free compression knob: under fixed truncation, most of the discarded context comes from the Pin side, and naive end truncation tends to remove exactly the long-tail metadata fields that often carry disambiguating evidence. We therefore treat sequence length as a joint modeling-and-systems choice. In addition to evaluating multiple context budgets, we carefully choose and order the compact set of Pin text fields used by the student, including synthetic captions, titles, descriptions, board titles, and historically engaged queries associated with the Pin. Our feature analyses suggest that historically engaged queries and descriptions are particularly valuable under tight token budgets, which motivates prioritizing them when context is scarce.

We also compare off-the-shelf 12-layer and 6-layer mMiniLM variants and carry forward 50-token and 100-token candidates into online evaluation. As shown in Table~\ref{tab:student_model_offline} and Appendix Table~\ref{tab:student_model_architecture_full_v2}, longer and deeper models are consistently more accurate but rapidly become impractical on the serving path. The 50-token, 6-layer configuration offered the best production trade-off, retaining most interaction benefits.  

In saturated single-host load tests, it adds 5 ms at p90 and reduces peak throughput by 16\%. Production autoscaling keeps p90 within 30 ms with approximately 15\% additional fleet capacity; Appendix~\ref{app:end_to_end_serving} provides the end-to-end benchmark details. 

\section{Experiments}
\label{sec:experiments}

In this section, we present our experiments on the proposed VLM-guided cross-encoder pipeline, including comparisons and ablations of key components, online A/B tests, and a qualitative case study to analyze the effectiveness of the proposed framework. 

\subsection{Experiment Setup}
\label{sec:experiment_setup}

\subsubsection{Training Data}

The VLM teacher is fine-tuned on approximately 0.8 million query-Pin pairs spanning multiple locales. The dataset combines human annotations with GPT-5-generated labels; the GPT-5 labels account for 3.75\% of pairs and extend coverage in locales with insufficient human annotations. On a validation subset containing both label sources, GPT-5 labels exactly matched human annotations on approximately 65\% of pairs. Against the gold-standard labels, GPT-5 labels achieved an RMSE of 0.28, compared with 0.34 for the corresponding human annotations, providing evidence that they are suitable as supplemental supervision. 

Student models train on dynamically generated teacher-distilled query-Pin pairs sampled from search logs. Human annotations are smaller in scale due to higher labeling cost, so they are reserved for teacher model training, calibration, and evaluation. Each training cycle samples search-log examples, runs VLM teacher inference on them to produce 5-level soft labels, and uses the resulting pairs as student training data. Student models are trained on 14 days of data, with approximately 6 million query-Pin pairs sampled per day. For the cross-encoder architecture experiment in Table~\ref{tab:student_model_online_v2}, the baseline and cross-encoder variants use matched training data, labels, and structured features, differing only in the cross-encoder configuration and maximum sequence length for a fair comparison. The component ablation in Table~\ref{tab:combined_ablation} additionally varies VLM teacher supervision. 

\subsubsection{Evaluation Dataset and Metrics}\label{sec:eval_data_and_metrics}

Offline evaluation on human-annotated datasets uses held-out examples that are disjoint from the teacher's training data. 
We sample 2,000 queries per locale and stratify Pins by relevance grade, ensuring all grades are well represented and enabling a more reliable assessment across the full relevance scale. Using the same strategy, we sample an additional evaluation set in English focusing on complex queries with multiple attributes. The combined evaluation set contains approximately 0.12 million query-Pin pairs. 

We evaluate the cross-encoder student on a similarly sized teacher-labeled set sampled from search logs, representative of production traffic, to assess distillation fidelity and justify the deployed configuration.
We report Accuracy, Root Mean Squared Error (RMSE)\footnote{The 5-dimensional soft prediction is converted to an expected value via a weighted sum over relevance grades for RMSE computation.}, and Quadratic Weighted Kappa (QWK) \citep{Cohen1968WeightedKN}, which together capture the alignment between predicted and true labels. 

For the online experiments, we construct predefined query sets\footnote{Evaluation queries are held out from the human-annotated training data to ensure unbiased evaluation.} following the stratified sampling approach of \citet{wang2026advancing} and report sDCG@$K$ and b5-sDCG@$K$. sDCG@K is a variant of standard nDCG@K that assumes the ideal ranking contains an unlimited supply of highly relevant results: 
\begin{equation}
\label{eq:sdcg}
    sDCG@K=\frac{\sum_{k=1}^K l_k / \log_2(1+k)}{\sum_{k=1}^K l_{\text{max}} / \log_2(1+k)},
\end{equation}
where 
$l_{\text{max}}$ is the highest possible label ($l_{\text{max}}=5$ in our setting), 
$l_k\in\{1,\dots,l_{\text{max}}\}$ 
is the relevance grade of the result at rank $k$. 
We use sDCG instead of nDCG for online comparisons because nDCG normalizes each arm against its own ideal ordering and may not reward an arm for surfacing more relevant Pins in the top $K$. In contrast, the fixed sDCG normalizer credits each additional relevant result. 
b5-sDCG@K binarizes the 5-level labels at grade 5 (L5 versus the rest) and is computed analogously. 
We use $K=8$ as a business choice to focus the evaluation on the top of the search feed. 

The two settings differ in scope: offline metrics assess the relevance model in isolation against ground-truth labels, while online metrics reflect its downstream impact on the full search stack through ranking and blending.

\subsubsection{Implementation Details}

The VLM teacher is fine-tuned with LoRA on eight NVIDIA A100 GPUs. The student initializes its text module from multilingual MiniLM checkpoints and is optimized against the VLM teacher's 5-level soft-label distribution. The production candidates use 6- or 12-layer transformer architectures with maximum sequence lengths of 50 or 100 tokens and a fixed 16-token query budget. At inference, the student supplies the relevance score consumed by the search stack as described in Section~\ref{sec:prob_statement}. Further implementation details are provided in Appendix~\ref{app:implementation}. 

\subsection{Offline Evaluation}

\subsubsection{VLM Teacher Evaluation}

To assess the benefit of visual grounding, we compare our fine-tuned Qwen3-VL-4B-Instruct model against the baseline teacher model from our predecessor work \citep{pinterest2024llmrelevance}, a text-only XLM-RoBERTa-large \citep{conneau-etal-2020-unsupervised, Liu2019RoBERTaAR} model that represents the Pin image via BLIP-generated synthetic captions \citep{li2022blip} as part of its textual input. For the multimodal variants, we replace the synthetic captions with the Pin image, keeping all other textual metadata identical. We additionally evaluate two ablations: text-only Qwen3-VL (with synthetic captions) and image-only Qwen3-VL (without textual metadata). Results are reported across three human-annotated evaluation sets: overall (all target locales), 
non-English queries, and English complex queries, as described in Section~\ref{sec:eval_data_and_metrics}. 

As shown in Table~\ref{tab:vlm_teacher_tab1_delta},
the full multimodal model (image + text) achieves +6.3\% accuracy, -16.6\% RMSE, and +5.6\% QWK on the overall set compared to the XLM-RoBERTa-large baseline, with consistent gains on non-English and complex-query sets. 
The gains of the text-only variant reflect increased model capacity, while the additional gains of the full multimodal variant confirm the value of direct visual understanding. 
Textual metadata is also critical: on the overall set, both the image-only and text-only variants achieve roughly half the accuracy gain of the full model, and the image-only model consistently underperforms the text-only model across the three sets, confirming that visual and textual signals are complementary. These results justify the fine-tuned VLM as the relevance teacher. Appendix~\ref{app:teacher_error_analysis} provides the error analysis and further discussion. 

\begin{table}[h!]
\centering
\caption{Offline performance lifts of Qwen3-VL-4B teacher variants (text-only, image-only, and multimodal) against the XLM-RoBERTa-large baseline across three human-annotated evaluation sets.}
\label{tab:vlm_teacher_tab1_delta}
\scalebox{0.8}{\begin{tabular}{llccc}
\toprule
\textbf{Model} & \textbf{Eval Set} & \textbf{Acc $\uparrow$} & \textbf{RMSE $\downarrow$} & \textbf{QWK $\uparrow$} \\
\midrule
\multirow{3}{*}{\shortstack[l]{Qwen3-VL-4B\\(text-only)}}
 & Overall     & $+3.5\%$ & $-7.7\%$ & $+2.9\%$ \\
 & Non-English & $+5.3\%$ & $-9.6\%$ & $+4.4\%$ \\
 & Complex     & $+0.9\%$ & $-3.2\%$ & $+0.9\%$ \\
\midrule
\multirow{3}{*}{\shortstack[l]{Qwen3-VL-4B\\(image-only)}}
 & Overall     & $+3.1\%$ & $-4.2\%$ & $+1.4\%$ \\
 & Non-English & $+4.9\%$ & $-7.4\%$ & $+3.0\%$ \\
 & Complex     & $-0.7\%$ & $+3.7\%$ & $-0.1\%$ \\
\midrule
\multirow{3}{*}{\shortstack[l]{\textbf{Qwen3-VL-4B}\\\textbf{(image+text)}}}
 & Overall     & $\mathbf{+6.3\%}$  & $\mathbf{-16.6\%}$ & $\mathbf{+5.6\%}$ \\
 & Non-English & $\mathbf{+7.3\%}$  & $\mathbf{-17.5\%}$ & $\mathbf{+7.9\%}$ \\
 & Complex     & $\mathbf{+4.8\%}$  & $\mathbf{-14.9\%}$ & $\mathbf{+3.0\%}$ \\
\bottomrule
\end{tabular}}
\end{table}

\subsubsection{Cross-Encoder Student Quality-Efficiency Trade-off}

\begin{table}[h!]
\caption{Offline quality and CUDA-graph throughput trade-offs for student candidates. Accuracy and RMSE use the teacher-label evaluation suite; 
throughput (batches/s) is measured at batch size 128 with CUDA graph, 
averaged over several runs. Relative changes from the no-cross-encoder baseline are shown in parentheses.}
  \label{tab:student_model_offline}
  \setlength{\tabcolsep}{4pt}
  \resizebox{\columnwidth}{!}{
\begin{tabular}{llccc}
\toprule
\textbf{Model} & \textbf{Seq} & \textbf{Acc}$\uparrow$ & \textbf{RMSE}$\downarrow$ & \textbf{Throughput}$\uparrow$ \\
\midrule
baseline (no CE) & -- & 0.790 & 0.521 & 1465.0 \\
\midrule
\multirow{4}{*}{mMiniLM-L6}
  & \underline{50}  & 0.793 (+0.4\%) & 0.487 (-6.5\%)  & \textbf{182.1 (-87.6\%)} \\
  & 100 & 0.803 (+1.7\%) & 0.463 (-11.1\%) & 83.0 (-94.3\%)  \\
  & 200 & 0.809 (+2.4\%) & 0.445 (-14.6\%) & 37.1 (-97.5\%)  \\
  & 256 & 0.809 (+2.4\%) & 0.441 (-15.4\%) & 27.5 (-98.1\%)  \\
\midrule
\multirow{4}{*}{mMiniLM-L12}
  & 50  & 0.801 (+1.4\%) & 0.474 (-9.0\%)  & 92.0 (-93.7\%)  \\
  & 100 & 0.805 (+1.9\%) & 0.445 (-14.6\%) & 41.0 (-97.2\%)  \\
  & 200 & 0.813 (+2.9\%) & \textbf{0.430 (-17.5\%)} & 17.0 (-98.8\%)  \\
  & 256 & \textbf{0.817 (+3.4\%)} & 0.436 (-16.3\%) & 12.8 (-99.1\%)  \\
\bottomrule
\multicolumn{5}{l}{\footnotesize Underline indicates the deployed configuration.} \\
\end{tabular}
}
\end{table}

With the VLM teacher established, we characterize the cross-encoder quality-throughput frontier on teacher-labeled data. Table~\ref{tab:student_model_offline} shows that increasing sequence length improves offline quality for both model depths but sharply reduces throughput. The 50-token, 6-layer variant remains the fastest student, while longer-context 12-layer variants provide the highest quality. The complete architecture comparison is provided in Appendix~\ref{app:student_architecture_sweep}. 

To complement the quality-throughput analysis, we benchmark the distillation fidelity of the 50-token, 6-layer student on a separate sample of 8.5 million teacher-labeled query-Pin pairs. On this sample, 95.3\% of the student's predictions fall within one grade of the teacher, with the highest disagreement rate at the rare L4 grade. Appendix~\ref{app:distillation_fidelity} provides the full confusion matrix and analysis. 

\subsubsection{VLM-Guided Cross-Encoder Framework} 

With both components individually validated, we ablate the full framework to isolate each one's contribution, 
using human-annotated data as ground truth. 
As shown in Table~\ref{tab:combined_ablation_offline}, both the cross-encoder and VLM teacher contribute to offline performance, and their combination yields the strongest overall results. The VLM teacher closes the image-understanding gap and accounts for most gains on the Overall and Non-English sets, where the VLM-only and full models perform similarly. The cross-encoder's incremental benefit is concentrated on complex queries: relative to the baseline, accuracy increases from +2.2\% to +3.0\% and RMSE improves from -6.2\% to -10.1\% when the cross-encoder is added. Consistently, the CE-only model also achieves its largest gains on complex queries (+1.6\% accuracy and -4.2\% RMSE), supporting the complementary role of fine-grained interaction modeling. 

To test whether visual grounding is retained after distillation, we train a cross-encoder student using supervision from a text-only Qwen3-VL-4B teacher and compare it with the student distilled from the image+text teacher. Both teachers are fine-tuned on the same approximately 0.8 million labeled pairs. The students use identical architectures, distillation data, inputs, and objectives, making teacher input modality the only experimental difference. Relative to text-only supervision, pixel-grounded supervision increases the overall accuracy gain from 3.1\% to 3.6\% and RMSE reduction from 5.6\% to 9.6\%. On complex queries, the accuracy gain increases from 1.2\% to 3.0\% and the RMSE reduction from 4.0\% to 10.1\%. These results show that visual grounding is retained after distillation. 

\begin{table}[h!]
\small
\caption{Ablation of key components on three human-annotated evaluation sets (CE: cross-encoder). CE variants share the mMiniLM-L6 architecture and 50-token inputs. Parentheses show changes from the no-CE, no-VLM baseline; bold indicates the best result for each evaluation set and metric. }
\label{tab:combined_ablation_offline}
\resizebox{\columnwidth}{!}{
\begin{tabular}{llccc}
\toprule
\textbf{Model} & \textbf{Eval Set} & \textbf{Acc}$\uparrow$ & \textbf{RMSE}$\downarrow$ & \textbf{QWK}$\uparrow$ \\
\midrule
\multirow{3}{*}{\shortstack[l]{baseline \\ (no CE, no VLM)}}
  & Overall      & 0.643 & 0.551 & 0.797 \\
  & Non-English  & 0.613 & 0.638 & 0.770 \\
  & Complex      & 0.693 & 0.404 & 0.855 \\
\midrule
\multirow{3}{*}{CE only}
  & Overall      & 0.646 (+0.5\%) & 0.548 (-0.5\%) & 0.800 (+0.4\%) \\
  & Non-English  & 0.617 (+0.7\%) & 0.637 (-0.2\%) & 0.774 (+0.5\%) \\
  & Complex      & 0.704 (+1.6\%) & 0.387 (-4.2\%) & 0.860 (+0.6\%) \\
\midrule
\multirow{3}{*}{\shortstack[l]{VLM teacher only \\ (image+text)}}
  & Overall      & \textbf{0.666} (+3.6\%) & 0.502 (-8.9\%) & 0.827 (+3.8\%) \\
  & Non-English  & \textbf{0.641} (+4.6\%) & \textbf{0.577} (-9.6\%) & 0.808 (+4.9\%) \\
  & Complex      & 0.708 (+2.2\%) & 0.379 (-6.2\%) & 0.865 (+1.2\%) \\
\midrule
\multirow{3}{*}{\shortstack[l]{VLM teacher \\
(text-only) + CE}}
    & Overall     & 0.663 (+3.1\%) & 0.520 (-5.6\%) & 0.815 (+2.3\%) \\
    & Non-English & \textbf{0.641} (+4.6\%) & 0.594 (-6.9\%) & 0.795 (+3.2\%) \\
    & Complex     & 0.701 (+1.2\%) & 0.388 (-4.0\%) & 0.860 (+0.6\%) \\
\midrule
\multirow{3}{*}{\textbf{\shortstack[l]{VLM teacher \\ (image+text) + CE}}}
  & Overall      & \textbf{0.666} (+3.6\%) & \textbf{0.498} (-9.6\%) & \textbf{0.829} (+4.0\%) \\
  & Non-English  & 0.640 (+4.4\%) & \textbf{0.577} (-9.6\%) & \textbf{0.811} (+5.3\%) \\
  & Complex      & \textbf{0.714} (+3.0\%) & \textbf{0.364} (-10.1\%) & \textbf{0.868} (+1.5\%) \\
\bottomrule
\end{tabular}
}
\end{table}

\subsection{Online Experiments}

We evaluate online performance with user-level randomized A/B tests. The short-term experiments compare cross-encoder configurations and component ablations using relevance metrics (Tables~\ref{tab:student_model_online_v2} and \ref{tab:combined_ablation}), while the two-month study measures longer-term engagement effects (Table~\ref{tab:long_term_isolation_v2}). Across experiments, all arms use the same training window and data volume, structured features, engagement model, retrieval, and blending; only the relevance model varies. The control is the prior production bi-encoder DCNv2 student trained from the baseline teacher. 

\subsubsection{Cross-Encoder Student Model}
To select the production operating point, we compare two \mbox{mMiniLM-L6} cross-encoders with maximum sequence lengths of 50 and 100 tokens. Following the evaluation protocol in Section~\ref{sec:experiment_setup}, we report judged relevance using sDCG and b5-sDCG on predefined evaluation query sets, where b5-sDCG measures the system's ability to place the highest-relevance (L5) results near the top of the ranking. The evaluation comprises approximately 5,000 queries from general US traffic, 2,000 US complex queries, and 10,000 queries across five international locales. 

\begin{table}[h!]
  \caption{Online A/B lifts over the student baseline. Each entry reports the percentage lift followed by its 95\% confidence interval in brackets. All lifts have $p<10^{-4}$. International rows report the minimum and maximum across measured international locales.}
  \label{tab:student_model_online_v2}
  \centering
  \small
  \begin{tabular*}{\columnwidth}{@{\extracolsep{\fill}}lcc@{}}
\toprule
\multicolumn{3}{c}{\textbf{sDCG}} \\
\cmidrule(lr){1-3}
\textbf{Query Set} & \textbf{50-tok} & \textbf{100-tok} \\
\midrule
US General  & +0.25 [0.22, 0.28] & +0.29 [0.26, 0.32] \\
US Complex  & +0.40 [0.33, 0.46] & +0.64 [0.55, 0.73] \\
International (min) & +0.14 [0.09, 0.18] & +0.17 [0.12, 0.23] \\
International (max) & +0.24 [0.20, 0.28] & +0.26 [0.19, 0.32] \\
\midrule
\multicolumn{3}{c}{\textbf{b5-sDCG}} \\
\cmidrule(lr){1-3}
\textbf{Query Set} & \textbf{50-tok} & \textbf{100-tok} \\
\midrule
US General  & +1.28 [1.12, 1.44] & +1.59 [1.42, 1.76] \\
US Complex  & +2.94 [2.28, 3.59] & +4.94 [4.14, 5.74] \\
International (min) & +0.61 [0.34, 0.89] & +1.03 [0.74, 1.32] \\
International (max) & +1.23 [0.97, 1.48] & +1.46 [1.16, 1.76] \\
\bottomrule
\end{tabular*}
\end{table}

Table~\ref{tab:student_model_online_v2} shows that both online-feasible cross-encoder variants improve relevance metrics across all query sets, with the largest gains on complex queries. This pattern is consistent with the importance of fine-grained query-Pin interaction modeling for compositional intent. On US complex queries, the 50-token model improves sDCG by +0.40\% and b5-sDCG by +2.94\%, while the 100-token model improves them by +0.64\% and +4.94\%, respectively. International b5-sDCG gains are also consistently positive across the evaluated locales. 
The 100-token variant provides the strongest quality, but the 50-token variant is the better production operating point. As shown in Table~\ref{tab:student_model_offline}, reducing the maximum sequence length from 100 to 50 more than doubles CUDA-graph throughput at batch size 128 (83.0 to 182.1 batches/s) while preserving most of the online relevance gain. We therefore selected the 50-token model for deployment.

\subsubsection{VLM-Guided Cross-Encoder Framework}

We assess the combined impact of the VLM-guided cross-encoder framework alongside ablations of each key component, isolating the contributions of the VLM teacher and the cross-encoder student. 
As shown in Table~\ref{tab:combined_ablation}, the VLM teacher and the cross-encoder each improve relevance on their own, and combining them gives the largest lift for both metrics on both query sets.
Adding the cross-encoder to the VLM-supervised student increases the b5-sDCG lift from 2.21\% to 3.08\% on US General queries ($p<0.01$) and from 4.11\% to 6.43\% on US Complex queries ($p<0.001$). On complex queries, this incremental improvement accounts for 36\% of the full model's b5-sDCG gain, indicating that the cross-encoder provides its greatest complementary benefit for complex multi-attribute queries.

\begin{table}[h!]
\caption{Online A/B lifts over the control baseline. Each entry reports the percentage lift followed by its 95\% confidence interval in brackets. The cross-encoder uses mMiniLM-L6 and 50-token sequences. All lifts have $p<10^{-6}$.}
\label{tab:combined_ablation}
\centering
\small
\begin{tabular*}{\columnwidth}{@{\extracolsep{\fill}}lcc@{}}
\toprule
\multicolumn{3}{c}{\textbf{US General}} \\
\cmidrule(lr){1-3}
\textbf{Model} & \textbf{sDCG} & \textbf{b5-sDCG} \\
\midrule
CE only & +0.25 [0.22, 0.28] & +1.28 [1.12, 1.44] \\
VLM teacher only & +0.58 [0.42, 0.73] & +2.21 [1.62, 2.80] \\
\textbf{VLM teacher + CE} & \textbf{+0.61 [0.51, 0.70]} & \textbf{+3.08 [2.58, 3.58]} \\
\midrule
\multicolumn{3}{c}{\textbf{US Complex}} \\
\cmidrule(lr){1-3}
\textbf{Model} & \textbf{sDCG} & \textbf{b5-sDCG} \\
\midrule
CE only & +0.40 [0.33, 0.46] & +2.94 [2.28, 3.59] \\
VLM teacher only & +0.65 [0.49, 0.81] & +4.11 [2.53, 5.69] \\
\textbf{VLM teacher + CE} & \textbf{+0.86 [0.71, 1.01]} & \textbf{+6.43 [4.96, 7.91]} \\
\bottomrule
\end{tabular*}
\end{table}

\subsubsection{Long-term Study}

Finally, we evaluate whether the short-horizon relevance gains translate into durable user value. The two-month user-level randomized A/B study includes approximately 12.5 million users per arm and compares the full VLM-guided cross-encoder with the prior production relevance student.

\begin{table}[h!]
\caption{Online metric lifts in the two-month A/B experiment relative to the prior production DCNv2 student trained from the baseline teacher. All metrics are statistically significant. }
\label{tab:long_term_isolation_v2}
\small
\centering
\resizebox{\columnwidth}{!}{\begin{tabular}{llr}
\toprule
\textbf{Category} & \textbf{Metric} & \textbf{Lift} \\
\midrule
\multirow{4}{*}{Search}
  & Impressions  & +2.3\% \\
  & Repins        & +5.4\% \\
  & Closeups      & +3.8\% \\
  & Long-clicks   & +3.3\% \\
\midrule
\multirow{3}{*}{Commercial}
  & Product repins              & +5.7\% \\
  & Product repin + long-click  & +5.7\% \\
  & Product closeups            & +3.4\% \\
\midrule
\multirow{2}{*}{Other}
  & Rate of sessions with at least one strong success action          & +0.3\% \\
  & Surface rate for fresh and emerging engagement & +2.8\% \\
\bottomrule
\end{tabular}}
\end{table}

Table~\ref{tab:long_term_isolation_v2} summarizes the observed lifts relative to the DCNv2 baseline without the cross-encoder. 
The search-behavior gains are all highly significant. Commercial intent metrics are consistently positive, while user-journey fulfillment and fresh content metrics also improve significantly. Taken together, the short-term A/B results and the long-term study support the same conclusion: a lightweight cross-encoder 
distilled from a high-quality teacher
materially improves search quality where semantic matching matters most, while remaining compatible with production latency and scalability constraints.

\subsection{Ablation Study}

\begin{figure*}[t]
    \centering
    \setlength{\tabcolsep}{1pt}
    \renewcommand{\arraystretch}{0.8}
    \setlength{\fboxsep}{0pt}
    \setlength{\fboxrule}{0.4pt}

    \newcommand{\pinimg}[1]{\fbox{\includegraphics[width=0.20\textwidth]{#1}}}
    \newcommand{\ranknum}[1]{{\scriptsize\textbf{#1}}}

    \begin{minipage}[t]{0.49\textwidth}
        \centering
        \textbf{(a) Cross-encoder contribution} \\[-1pt]
        \textit{Query: ``christmas group costumes friends''} \\[6pt]
        \begin{tabular}{cc@{\hspace{8pt}}|@{\hspace{8pt}}cc}
            \multicolumn{2}{c}{\textbf{Before CE}} & \multicolumn{2}{c}{\textbf{After CE}} \\[4pt]
            \ranknum{\#1} & \ranknum{\#2} & \ranknum{\#1} & \ranknum{\#2} \\[2pt]
            \pinimg{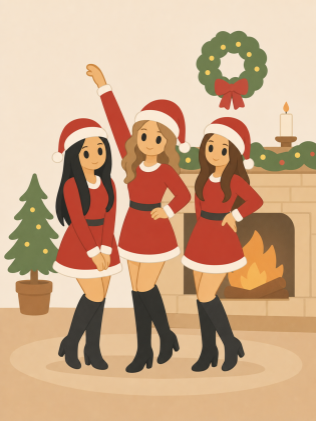} &
            \pinimg{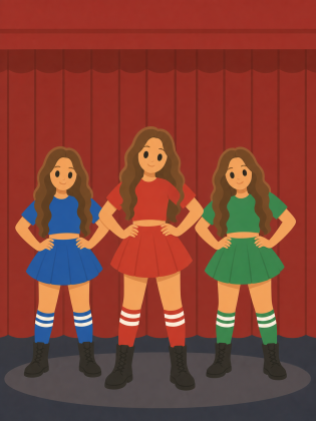} &
            \pinimg{figures/CE_santa.png} &
            \pinimg{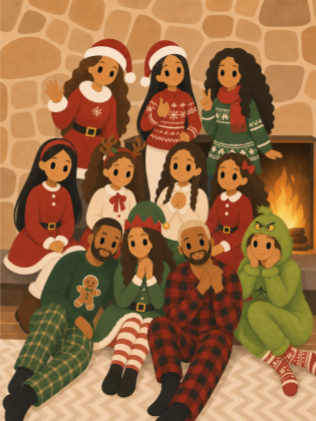} \\[2pt]
            \ranknum{\#3} & \ranknum{\#4} & \ranknum{\#3} & \ranknum{\#4} \\[2pt]
            \pinimg{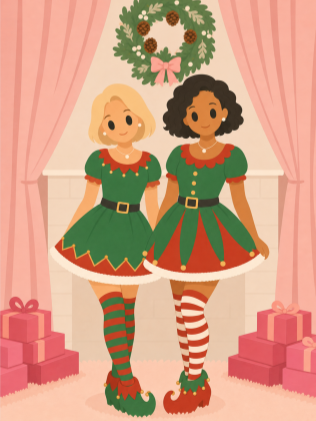} &
            \pinimg{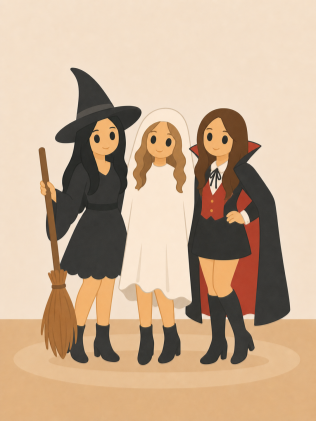} &
            \pinimg{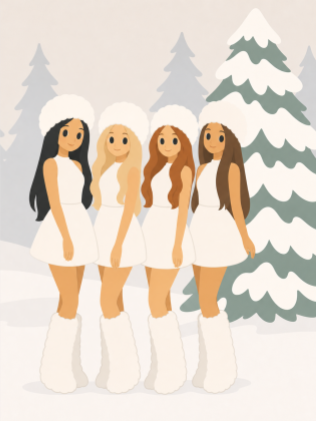} &
            \pinimg{figures/CE_elf_duo.png} \\
        \end{tabular}
    \end{minipage}%
    \hspace{4pt}%
    \begin{minipage}[t]{0.49\textwidth}
        \centering
        \textbf{(b) VLM teacher contribution} \\[-1pt]
        \textit{Query: ``almond nails short one color''} \\[6pt]
        \begin{tabular}{cc@{\hspace{8pt}}|@{\hspace{8pt}}cc}
            \multicolumn{2}{c}{\textbf{CE only}} & \multicolumn{2}{c}{\textbf{CE + VLM}} \\[4pt]
            \ranknum{\#1} & \ranknum{\#2} & \ranknum{\#1} & \ranknum{\#2} \\[2pt]
            \pinimg{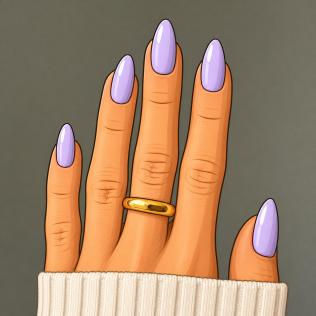} &
            \pinimg{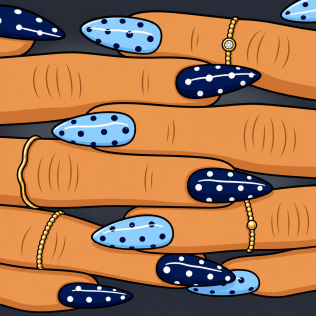} &
            \pinimg{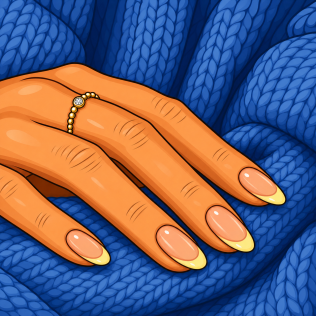} &
            \pinimg{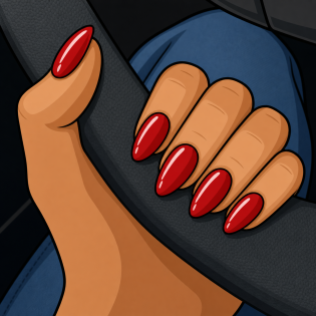} \\[2pt]
            \ranknum{\#3} & \ranknum{\#4} & \ranknum{\#3} & \ranknum{\#4} \\[2pt]
            \pinimg{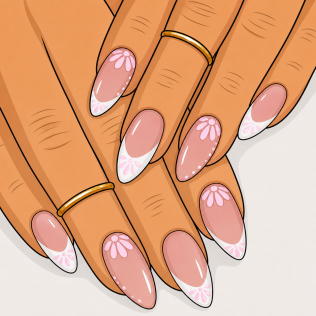} &
            \pinimg{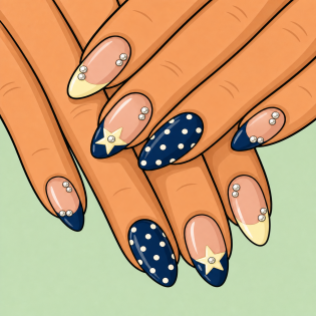} &
            \pinimg{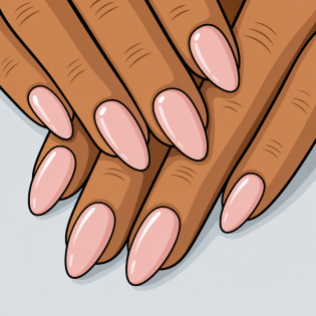} &
            \pinimg{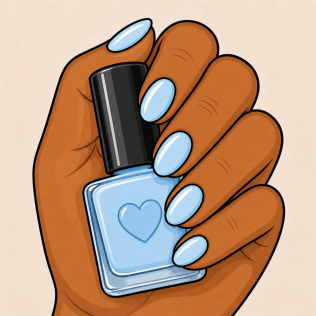} \\
        \end{tabular}
    \end{minipage}

    \caption{Top-4 ranked results displayed as 2$\times$2 mobile grids. \textbf{(a)} For ``christmas group costumes friends'', the cross-encoder demotes Pins whose images only partially match the query. \textbf{(b)} For ``almond nails short one color'', VLM teacher supervision further improves satisfaction of compound visual constraints, including short almond-shaped nails in a single color. }
    \Description{Two side-by-side ranking comparisons, each showing four results before and after a model change. Panel (a) compares rankings before and after adding the cross-encoder for the query ``christmas group costumes friends''. Adding the cross-encoder demotes Pins with off-topic images, which previously confused the model without a cross-encoder. Panel (b) compares a cross-encoder-only ranking with a cross-encoder plus VLM supervision ranking for the query ``almond nails short one color''. Among cross-encoder students, VLM teacher supervision further improves visual understanding of complex requirements such as ``short almond-shape'' and ``one-color''.}

    \label{fig:ranking_comparison}
\end{figure*}

\subsubsection{VLM Teacher Model Size} 
We benchmark different model sizes in the Qwen3-VL family on human-annotated evaluation sets alongside their inference throughput to justify our choice of the 4B model. To capture ranking quality beyond pointwise metrics, we also report nDCG. As shown in Table \ref{tab:vlm_size_ablation}, the 
QWK and nDCG improve consistently from 2B to 4B, but the gains from 4B to 8B are marginal
(+0.2\% QWK) while throughput drops by 26\%. The 4B model therefore offers the best accuracy-throughput trade-off, and we select it as the teacher model to generate training labels for the cross-encoder student model.

\begin{table}[h!]
  \caption{Offline evaluation of Qwen3-VL model size variants on human-annotated evaluation sets, with batch inference throughput (samples/sec). TP denotes throughput; $\Delta$QWK and $\Delta$TP are relative to the previous model size.
  }
  \label{tab:vlm_size_ablation}
  \resizebox{\columnwidth}{!}{
\begin{tabular}{lccccc}
\toprule
\textbf{Model} & \textbf{QWK}$\uparrow$ & \textbf{nDCG}$\uparrow$ & \textbf{Throughput}$\uparrow$ & \textbf{$\Delta$QWK} & \textbf{$\Delta$TP} \\
\midrule
2B                  & 0.823 & 0.993 & 174 & --     & --      \\   
\underline{4B}
& 0.831 & 0.994 & 135 & +1.0\% & -22.4\% \\
8B                  & 0.833 & 0.994 & 100 & +0.2\% & -25.9\% \\
\bottomrule
\multicolumn{6}{l}{\footnotesize Underline indicates the selected configuration.} \\
\end{tabular}
}
\end{table}

\subsubsection{Cross-Encoder Model Depth and Sequence Length} 

Reducing encoder depth below six layers generally degrades accuracy by up to 0.9\% across the 50- and 30-token settings (Table~\ref{tab:student_layer_pruning}). 
At 50 tokens, the six-layer student already meets the serving budget, and reducing it further to two layers increases RMSE from 0.487 to 0.525 (+7.8\%).
The 100-token mMiniLM-L6 variant achieves 1.3\% higher accuracy but 54\% lower throughput than the 50-token variant, supporting the deployed 50-token, 6-layer configuration. Full results appear in Appendix~\ref{sec:student_layer_seq_len_ablation}. 

\subsubsection{Token Budget Allocation}

Leave-one-out and integrated gradients analyses \citep{sundararajan2017ig} highlight historically engaged queries and descriptions as influential Pin textual metadata. Under a 50-token budget, a sequence-tuned allocation strategy outperforms naive hard truncation by +0.3\% accuracy and -0.7\% RMSE.
Full results are reported in Appendix~\ref{sec:student_seq_composition}.

\subsection{Case Study}

The two examples isolate different components of the framework. Figure~\ref{fig:ranking_comparison}(a) compares the prior production bi-encoder DCNv2 student with the cross-encoder student, while Figure~\ref{fig:ranking_comparison}(b) holds the cross-encoder fixed and compares supervision from the prior caption-mediated text-only teacher with the pixel-grounded VLM teacher. 

Figure~\ref{fig:ranking_comparison}(a) qualitatively illustrates how the cross-encoder better captures compositional intent for ``christmas group costumes friends.'' It promotes results jointly matching the Christmas, group-costume, and friends attributes, including coordinated winter imagery, while demoting partial matches such as non-Christmas group costumes. This demonstrates improved attribute binding over the coarse semantic matching of the pre-CE ranker. 

Figure \ref{fig:ranking_comparison}(b)
shows that adding VLM teacher supervision on top of the cross-encoder further improves ranking for visually specific queries such as ``almond nails short one color.'' In this case, the combined CE+VLM system better prioritizes solid-color, short almond nail designs and pushes down results with multiple colors or mismatched nail shapes. 
Together, these examples show that CE improves semantic matching, while VLM adds stronger grounding for fine-grained visual attributes. 

\section{Conclusion and Future Work}

We presented a framework for text-to-image search relevance at production scale, in which a fine-tuned VLM teacher distills graded, visually grounded relevance predictions into a hybrid cross-encoder student that integrates query-Pin cross-attention with a structured feature stack. Multiple serving optimizations, including split offline/online tokenization, CUDA-graph-compatible sequence assembly, FP8 quantization, and joint depth-sequence tuning, make cross-encoder serving practical at Pinterest scale. Offline ablations show the VLM teacher and cross-encoder student each contribute independently, with the full combination yielding the largest gains. Online A/B tests confirm consistent relevance gains across general, complex, and international query sets. Component ablations show that VLM teacher supervision provides the larger individual gain, while combining it with the cross-encoder performs best, particularly on complex queries. The resulting quality-throughput trade-off motivates the 50-token, 6-layer deployment. 

Although evaluated on Pinterest search, the framework can extend to other multimodal retrieval settings such as e-commerce product search, where complex queries often depend on multiple visual attributes and compositional intent. Its serving optimizations are also model-agnostic and applicable to latency-constrained cross-encoder deployments. 

Future work will investigate enriching the Pin-side sequence with image-derived representations, exploring different distillation objectives, and allocating token budgets adaptively. Broader evaluation across locales and query types will be important as search behavior and content evolve.

\begin{acks}
We thank Tao Mo, Nazanin Farahpour, Aditya Mantha, and Kousik Rajesh for their contributions to model serving, and Raymond Liu, Jinfeng Rao, Krishna Kamath, Sai Xiao, Assaf Broitman, and Kurchi Subhra Hazra for their feedback and support. 
\end{acks}

\bibliographystyle{ACM-Reference-Format}
\balance
\bibliography{main}

\appendix

\begin{table*}[!t]
  \caption{Sequence-length and depth ablation on teacher-labeled data. Overall and non-English subsets report accuracy and RMSE. CUDA Graph latency (ms/batch) and throughput (batches/s) use batch size 128 and are averaged over several runs. Relative changes from the no-cross-encoder baseline are shown in parentheses.}
  \label{tab:student_model_architecture_full_v2}
\small
\setlength{\tabcolsep}{3.5pt}
\resizebox{\textwidth}{!}{
\begin{tabular}{llcccccc}
\toprule
\textbf{Model} & \textbf{Seq} &
\multicolumn{2}{c}{\textbf{Overall}} &
\multicolumn{2}{c}{\textbf{Non-English}} &
\multicolumn{2}{c}{\textbf{CUDA Graph}} \\
\cmidrule(lr){3-4}\cmidrule(lr){5-6}\cmidrule(lr){7-8}
& & \textbf{Acc}$\uparrow$ & \textbf{RMSE}$\downarrow$
& \textbf{Acc}$\uparrow$ & \textbf{RMSE}$\downarrow$
& \textbf{Latency}$\downarrow$
& \textbf{Throughput}$\uparrow$ 
\\
\midrule
DCNv2 (no CE)
& -- &
0.790 & 0.521 &
0.774 & 0.596 & \textbf{0.683} & \textbf{1464.979} \\
\midrule
\multirow{5}{*}{mMiniLM-L6}
& \underline{50} & 0.793 (+0.38\%) & 0.487 (-6.53\%) & 0.770 (-0.52\%) & 0.566 (-5.03\%) & \textbf{5.492} (+708.21\%) & \textbf{182.088} (-87.63\%) \\
& 100 & 0.803 (+1.65\%) & 0.463 (-11.13\%) & 0.778 (+0.52\%) & 0.540 (-9.40\%) & 12.055 (+1667.03\%) & 82.951 (-94.34\%) \\
& 150 & 0.808 (+2.28\%) & 0.454 (-12.86\%) & 0.784 (+1.29\%) & 0.530 (-11.07\%) & 19.114 (+2712.65\%) & 52.318 (-96.44\%) \\
& 200 & 0.809 (+2.41\%) & 0.445 (-14.59\%) & 0.784 (+1.29\%) & 0.520 (-12.75\%) & 26.946 (+3860.58\%) & 37.112 (-97.48\%) \\
& 256 & 0.809 (+2.41\%) & 0.441 (-15.36\%) & 0.784 (+1.29\%) & 0.516 (-13.42\%) & 36.372 (+5243.27\%) & 27.496 (-98.13\%) \\
\midrule
\multirow{5}{*}{mMiniLM-L12}
& 50  & 0.801 (+1.39\%) & 0.474 (-9.02\%) & 0.779 (+0.65\%) & 0.553 (-7.21\%) & 10.875 (+1486.50\%) & 91.959 (-93.70\%) \\
& 100 & 0.805 (+1.90\%) & 0.445 (-14.59\%) & 0.779 (+0.65\%) & 0.520 (-12.75\%) & 24.372 (+3442.22\%) & 41.031 (-97.18\%) \\
& 150 & 0.810 (+2.53\%) & 0.441 (-15.36\%) & 0.784 (+1.29\%) & 0.518 (-13.09\%) & 39.319 (+5675.81\%) & 25.435 (-98.27\%) \\
& 200 & 0.813 (+2.91\%) & \textbf{0.430} (-17.47\%) & 0.787 (+1.68\%) & \textbf{0.506} (-15.10\%) & 58.858 (+8485.50\%) & 16.990 (-98.84\%) \\
& 256 & \textbf{0.817} (+3.42\%) & 0.436 (-16.31\%) & \textbf{0.793} (+2.45\%) & 0.510 (-14.43\%) & 78.215 (+11334.17\%) & 12.785 (-99.13\%) \\
\bottomrule
\multicolumn{8}{l}{\footnotesize Underline indicates the deployed configuration.} \\
\end{tabular}
}
\end{table*}

\section{Implementation Details}
\label{app:implementation}

\subsection{VLM Teacher Fine-tuning}

The Qwen3-VL teacher is fine-tuned with LoRA rank 16, $\alpha=64$, and dropout 0.05. Input prompts are capped at 1,024 text tokens, and images are capped at 512 patches. We train in bfloat16 on eight NVIDIA A100 GPUs using AdamW with a base learning rate of $5\times10^{-5}$, a cosine-annealing schedule with warmup, 25,000 optimization steps, and a per-device batch size of 4. LoRA adapters are applied to the language model, while the vision tower and aligner remain frozen. Gradient checkpointing and optimizer-state sharding reduce memory footprint and improve training efficiency.

\subsection{Cross-Encoder Student}

We initialize the student text module from multilingual MiniLMv2-L6 or MiniLMv2-L12. The primary online candidates use the 6-layer checkpoint and process 14 days of distilled training data. Batch sizes and optimization schedules are adjusted for each model to accommodate the different memory footprints. Training uses bfloat16 on eight NVIDIA A100 GPUs, and the student minimizes cross-entropy against the VLM teacher's 5-level soft-label distribution.

We reserve 16 tokens for the query and allocate the remaining context to Pin synthetic captions, titles, descriptions, board titles, and historically engaged queries. Pin text is tokenized offline each day and stored with the Pin features, whereas each query is tokenized once per request and reused across candidates. The same assembly logic is used during training and serving.

\subsection{CUDA Graph Benchmark Protocol}

The throughput measurements use the student-only TorchScript artifact with CUDA graphs. We report CUDA-graph replay latency in milliseconds per batch and throughput in batches per second at batch size 128. Results are averaged over several runs, each following 100 warm-up and 200 measured iterations. These are model-only microbenchmarks rather than end-to-end serving measurements.

\subsection{End-to-End Serving Benchmark}
\label{app:end_to_end_serving}

We compare the baseline (no CE) and 6-layer, 50-token cross-encoder under matched single-host load tests on AWS g6e.4xlarge hosts, each with one NVIDIA L40S GPU and 16 vCPUs, at 200-650 queries per second. Latencies cover the combined engagement and relevance call, with the same engagement model in both configurations, and include queueing delay on a single saturated host. The cross-encoder adds approximately 5 ms at p90 and reduces peak throughput by 16\% (Table~\ref{tab:end_to_end_serving}), in line with the approximately 15\% additional fleet capacity. Its relative end-to-end impact is smaller than the model-only result in Table~\ref{tab:student_model_offline} because the baseline relevance model accounts for only a small fraction of end-to-end latency alongside the engagement model and shared serving overhead. Production autoscaling keeps p90 within the 30 ms target.

\begin{table}[!ht]
\caption{End-to-end serving performance on one host. The throughput change is relative to the no-CE baseline.}
\label{tab:end_to_end_serving}
\centering
\small
\setlength{\tabcolsep}{3.5pt}
\resizebox{0.8\columnwidth}{!}{
\begin{tabular}{lcccc}
\toprule
\multirow{2}{*}{\textbf{Model}} &
\multicolumn{3}{c}{\textbf{Latency (ms)}} &
\multirow{2}{*}{\shortstack{\textbf{Throughput}\\\textbf{(items/s)}}} \\
\cmidrule(lr){2-4}
& \textbf{p50} & \textbf{p90} & \textbf{p99} & \\
\midrule
Baseline (no CE) & 20.5 & 30 & 38 & 37.0K \\
mMiniLM-L6 & 25 & 35 & 44 & 31.1K (-16\%) \\
\bottomrule
\end{tabular}
}
\end{table}

\section{Additional Model Analysis}

\subsection{VLM Teacher Error Analysis}
\label{app:teacher_error_analysis} 

The teacher is constrained and fine-tuned to output a single relevance-label token from ``1'' through ``5'' rather than free-form text, which limits conventional free-form hallucination. However, it may still produce relevance judgments that differ from human assessments. Our qualitative error analysis identifies two recurring patterns. 
First, the teacher sometimes interprets content-type terms as strict visual constraints. For queries containing terms such as ``tattoo'' or ``quotes,'' human raters may consider the correct subject in a transferable form highly relevant, such as a tattoo design shown on paper rather than skin. The VLM teacher tends to penalize these results because the requested content type is not depicted literally, resulting in under-scoring.
Second, the VLM teacher may match the query's head noun while overlooking a modifier. For example, for ``quick hairstyles for little girls natural hair,'' it may recognize a relevant hairstyle while failing to enforce age, gender, hair type, color, pattern, or accessory constraints. This produces over-scoring for results that match the general category but not the full compositional intent.

\subsection{Teacher-Student Distillation Fidelity}
\label{app:distillation_fidelity}

To quantify the fidelity of distillation, we compare the deployed student's predictions with VLM teacher labels on 8.5 million query-Pin pairs (Table~\ref{tab:teacher_student_confusion}). Exact agreement is 84.9\%, and 95.3\% of predictions fall within one grade of the teacher. Most disagreements occur between neighboring grades. Large reversals are uncommon: only 1.5\% of teacher-L1 pairs are assigned L5 by the student. Disagreement is concentrated at L4, the rarest grade at 5.0\% of the data, with predictions shifted primarily to L5 (36.7\%) or L3 (15.1\%). Thus, most fidelity loss occurs between adjacent relevance levels rather than between clearly relevant and irrelevant examples. 

\begin{table}[!h]
\caption{Teacher-student grade confusion matrix on 8.5 million query-Pin pairs (row-normalized, \%). Bold indicates exact agreement.}
\label{tab:teacher_student_confusion}
\centering
\small
\setlength{\tabcolsep}{6pt}
\begin{tabular}{lrrrrr}
\toprule
& \multicolumn{5}{c}{\textbf{CE Student grade}} \\
\cmidrule(lr){2-6}
\textbf{VLM Teacher grade} & \textbf{L1} & \textbf{L2} &
\textbf{L3} & \textbf{L4} & \textbf{L5} \\
\midrule
L1 & \textbf{85.4} & 10.9 & 2.2 & 0.0 & 1.5 \\
L2 & 5.2 & \textbf{80.3} & 13.0 & 0.2 & 1.4 \\
L3 & 1.0 & 8.4 & \textbf{76.9} & 3.2 & 10.5 \\
L4 & 0.1 & 1.3 & 15.1 & \textbf{46.8} & 36.7 \\
L5 & 0.2 & 0.3 & 2.9 & 1.6 & \textbf{94.9} \\
\bottomrule
\end{tabular}
\end{table}

\section{Additional Student Ablations}
\label{sec:student_ablations}

\subsection{Extended Student Architecture Sweep}
\label{app:student_architecture_sweep}

Table~\ref{tab:student_model_architecture_full_v2} reports the controlled depth and sequence-length sweep on the VLM-teacher-labeled evaluation set.
All cross-encoder variants are compared with the same no-cross-encoder baseline on the identical evaluation set.
Longer contexts generally improve accuracy and RMSE for both depths. Among all variants, the 256-token 12-layer model achieves the best overall accuracy, while the 200-token 12-layer model attains the best RMSE. Within the 6-layer family, the 256-token variant gives the strongest RMSE.

\subsection{Layer and Sequence Length Reduction}
\label{sec:student_layer_seq_len_ablation}

On the teacher-labeled evaluation sets, pruning below six layers causes a modest but consistent quality drop, as shown in Table \ref{tab:student_layer_pruning}. At 50 tokens, the 5-layer model stays closest to the 6-layer reference on accuracy, while deeper pruning yields generally larger quality degradation. On the CUDA-graph benchmark side, pruning from 6 to 2 layers with a 50-token sequence reduces latency by 57.7\% and more than doubles throughput; reducing sequence length from 50 to 30 tokens at 6 layers provides a smaller but meaningful 33.5\% latency reduction.

These results confirm the 6-layer, 50-token configuration as the quality anchor, with layer pruning available as a controlled lever for trading quality against serving cost.

\begin{table}[!h]
  \caption{Layer-pruning ablations on the
  teacher-labeled evaluation sets
  used in Table~\ref{tab:student_model_architecture_full_v2}. Seq=50 and Seq=30 latency (ms/batch) and throughput (batches/s) come from CUDA-graph benchmarks. }
  \label{tab:student_layer_pruning}
  \centering
  \small
\resizebox{\columnwidth}{!}{\begin{tabular}{llcccc}
\toprule
\textbf{Seq} & \textbf{Layers} & \textbf{Acc}$\uparrow$ & \textbf{RMSE}$\downarrow$ & 
\textbf{Latency}$\downarrow$ & \textbf{Throughput}$\uparrow$ 
\\
\midrule
\multirow{5}{*}{50} & 6$^\dagger$ & \textbf{0.793} & \textbf{0.487} & 5.73 & 174.4 \\
& 5           & 0.792 (-0.1\%) & 0.504 (+3.5\%) & 4.91 (-14.3\%) & 203.7 (+16.7\%) \\
& 4           & 0.787 (-0.8\%) & 0.501 (+2.9\%) & 4.08 (-28.9\%) & 245.4 (+40.6\%) \\
& 3           & 0.790 (-0.4\%) & 0.511 (+4.9\%) & 3.21 (-44.0\%) & 311.4 (+78.7\%) \\
& 2    & 0.787 (-0.8\%) & 0.525 (+7.8\%) & 2.43 (-57.7\%) & 411.0 (+136.2\%) \\
\midrule
\multirow{5}{*}{30} & 6$^\dagger$ & \textbf{0.792} & \textbf{0.506} & 3.81 & 262.7 \\
& 5           & 0.787 (-0.6\%) & 0.517 (+2.2\%) & 3.30 (-13.2\%) & 303.1 (+15.3\%) \\
& 4           & 0.785 (-0.9\%) & 0.515 (+1.8\%) & 2.75 (-27.9\%) & 363.1 (+38.6\%) \\
& 3           & 0.788 (-0.5\%) & 0.523 (+3.4\%) & 2.26 (-40.2\%) & 441.7 (+67.2\%) \\
& 2    & 0.786 (-0.8\%) & 0.519 (+2.6\%) & 1.78 (-53.4\%) & 561.1 (+114.5\%) \\
\bottomrule
\multicolumn{6}{p{\columnwidth}}{\footnotesize \raggedright $^\dagger$Unpruned 6-layer reference. } \\
\end{tabular}}
\end{table}

\subsection{Sequence Composition}
\label{sec:student_seq_composition}

At a 50-token budget, the model cannot retain all available Pin text fields. We compare field-order truncation with a sequence-tuned variant that prioritizes informative fields and reallocates unused tokens. 

\begin{table}[!ht]
\caption{Sequence-composition comparison at 50 tokens on a separate teacher-labeled set. The baseline uses field-order truncation; the tuned variant prioritizes fields by attribution and reallocates unused tokens. } 
\label{tab:student_sequence_composition}
  \small
  \centering
\begin{tabular}{lcc}
\toprule
\textbf{Variant} & \textbf{Acc}$\uparrow$ & \textbf{RMSE}$\downarrow$ \\
\midrule
Baseline & 0.879 & 0.673 \\
\textbf{Sequence-tuned variant} & \textbf{0.882 (+0.3\%)} & \textbf{0.668 (-0.7\%)} \\
\bottomrule
\end{tabular}
\end{table}

\begin{table}[h!]
\caption{Input-field importance at 256 tokens, measured by leave-one-out accuracy change and mean absolute integrated-gradients attribution.}
\label{tab:student_field_importance}
\small
\centering
\resizebox{\columnwidth}{!}{\begin{tabular}{lcc}
\toprule
\textbf{Input field} & \textbf{Accuracy change} & \textbf{Integrated gradients} \\
                     & \textbf{when removed}    & \textbf{Mean attribution} \\
\midrule
Historically engaged queries & $-2.26\%$ & 1.54 \\
Description                  & $-0.56\%$ & 1.02 \\
Synthetic caption            & $-1.02\%$ & 0.74 \\
Title                        & $-0.68\%$ & 0.68 \\
Board title                  & $-0.56\%$ & 0.33 \\
\bottomrule
\end{tabular}}
\end{table}

As shown in Table~\ref{tab:student_sequence_composition}, the sequence-tuned variant modestly improves both accuracy and RMSE. To guide token allocation, we estimate field importance using leave-one-out accuracy changes and mean absolute integrated-gradients token attribution \citep{sundararajan2017ig}. Table~\ref{tab:student_field_importance} identifies historically engaged queries as the most influential field and descriptions as the second-highest by attribution, supporting their prioritization within the 50-token budget.

\end{document}